\documentclass[12pt]{article}

\usepackage[utf8]{inputenc}
\usepackage[T1]{fontenc}
\usepackage{lmodern}
\usepackage{microtype}
\usepackage[margin=1in]{geometry}
\usepackage{lineno}
\usepackage{authblk}

\usepackage{amsmath}
\usepackage{amssymb}
\usepackage{amsthm}
\usepackage{mathtools}

\usepackage{graphicx}        % \includegraphics{figure.pdf}
\graphicspath{{figures/}{./}}
\usepackage{xcolor}
\usepackage{booktabs}
\usepackage{enumitem}
\usepackage{tikz}
\usepackage{algorithm}
\usepackage{algpseudocode}

\usepackage[colorlinks=true,
            linkcolor=blue!60!black,
            citecolor=green!50!black,
            urlcolor=blue!60!black]{hyperref}
\usepackage[capitalize,nameinlink]{cleveref}

\usepackage{aliascnt}
\newcommand{\newsiblingtheorem}[2]{%
  \newaliascnt{#1}{theorem}%
  \newtheorem{#1}[#1]{#2}%
  \aliascntresetthe{#1}%
  \crefname{#1}{#2}{#2s}}

\theoremstyle{plain}
\newtheorem{theorem}{Theorem}[section]
\newsiblingtheorem{lemma}{Lemma}
\newsiblingtheorem{proposition}{Proposition}
\newsiblingtheorem{corollary}{Corollary}
\newsiblingtheorem{claim}{Claim}
\newsiblingtheorem{observation}{Observation}
\newsiblingtheorem{conjecture}{Conjecture}
\newsiblingtheorem{fact}{Fact}

\theoremstyle{definition}
\newsiblingtheorem{definition}{Definition}
\newsiblingtheorem{example}{Example}
\newsiblingtheorem{problem}{Problem}
\newsiblingtheorem{question}{Question}

\theoremstyle{remark}
\newsiblingtheorem{remark}{Remark}
\numberwithin{equation}{section}

\newcommand{\N}{\mathbb{N}}

\newcommand{\sat}{\textnormal{sat}}
\newcommand{\var}{\textnormal{var}}
\newcommand{\head}{\textnormal{head}}
\newcommand{\tail}{\textnormal{tail}}
\newcommand{\fiber}{\textnormal{fiber}}
\newcommand{\shift}{\mathbb{S}}
\newcommand{\outdeg}{\textnormal{outdeg}}
\newcommand{\pfrac}[2]{\left(\frac{#1}{#2}\right)}

\newcommand{\inuar}{\in_{\textnormal{u.a.r.}}}

\newcommand{\xx}{[[\mathbf{x}]]}
\newcommand{\bb}{[[\mathbf{b}]]}

\newcommand{\oneinclusion}{\textup{\texttt{one-inclusion}}}
\newcommand{\oneinclusionnoduplicates}{\textup{\texttt{one-inclusion-no-duplicates}}}
\newcommand{\plurality}{\textup{\texttt{plurality}}}

\newcommand{\cube}{\{1,2,3\}}
\newcommand{\conceptspace}{C}

\newcommand{\vcdim}{\textnormal{VC-dim}}

\newcommand{\threecolorings}{\textup{\textnormal{3-colorings}}}
\newcommand{\ourmaxdegree}[1]{3#1}

\usepackage[normalem]{ulem}

\newcommand{\juliandurch}{\bgroup\markoverwith{\textcolor{blue}{\rule[0.5ex]{2pt}{0.8pt}}}\ULon}

\newcommand{\norm}[1]{\|#1\|}
\newcommand{\debski}{D{\k{e}}bski, Piecyk, and Rz{\k{a}}{\.{z}}ewski}
\newcommand{\groenland}{Groenland, Koerts, and Spirkl}

\DeclareMathOperator{\poly}{poly}

\DeclarePairedDelimiter{\floor}{\lfloor}{\rfloor}

\title{3-Colorability of Graphs of Diameter 2 in Quasi-Polynomial Time via PAC List Learning}

\author[1]{Julian Albert}
\author[2]{Christoph Brause}
\author[3]{Maximilian Krone}
\author[1]{Dominik Scheder}

\affil[1]{TU Chemnitz}
\affil[2]{TU Bergakademie Freiberg}
\affil[3]{TU Ilmenau}

\date{}

\begin{document}

\maketitle

\begin{abstract}
  We present a deterministic quasipolynomial-time algorithm for 3-coloring graphs of diameter 2. Previously, the best known running time was $2^{O(n^{1/3} \log^2 n)}$~\cite{DebskiPR2021}. We first show that for any diameter-2 graph, the set of proper 3-colorings has VC-dimension at most $\log (n+1)$. This implies that proper 3-colorings are PAC list learnable~\cite{CharikarPabbaraju}; from this one can build a sample compression scheme and brute-force over all compressed representations. Each reconstructed hypothesis gives a list of two colors for each vertex; the problem thus restricted can be solved by a reduction to 2-SAT. 

  We show how to implement the PAC list learner and the reconstruction algorithm efficiently even though the set of proper 3-colorings is unknown: it suffices to give the learner a set $H$ of precolorings defined on the sample points and the query that (1) contains all restrictions of proper 3-colorings and (2) also has small VC dimension.
\end{abstract}

\section{Introduction}

The problem of deciding whether a given graph can be properly colored using $k \geq 3$ colors, for short \emph{$k$-colorability}, is one of the most central NP-complete problems. Several subclasses of graphs have been investigated as to whether we can find efficient---or at least significantly improved---algorithms. Among those are graphs of bounded diameter. The diameter of a graph is the maximum shortest-path distance between any pair $u,v$ of vertices.

By creating a new vertex $s$ and connecting it to every vertex of $G$, we can reduce 3-colorability of $G$ to 4-colorability of $G+s$, which has diameter 2. The standard reduction from NAE-SAT (Theorem 9.8 in~\cite{PapadimitriouComputationalComplexity}) to 3-colorability produces a graph that has diameter 4. This leaves us with two non-trivial cases: 3-colorability of graphs with diameter 2 and diameter 3. 

Mertzios and Spirakis~\cite{MertziosSpirakis2016} reduce $3$-colorability for general graphs to $3$-colorability of graphs with diameter 3, proving NP-completeness. Their reduction produces a graph with $O(n^2)$ vertices. This rules out a $2^{o(\sqrt{n})}$ algorithm unless ETH fails. Since exactly that did recently happen~\cite{openAI-ETH-false}, complexity theorists have retreated and dug a new trench, conjecturing that $3$-SAT cannot be solved in time $2^{n^{1-\epsilon}}$ for any $\epsilon > 0$ (\emph{Weak ETH}~\cite{ethdeadlonglive, ETH26SanDiego, szeider2026after}); under this assumption, the reduction of Mertzios and Spirakis rules out a $2^{n^{0.4999}}$-algorithm for 3-colorability of diameter-3 graphs. \debski~\cite{DebskiPR2021} give an algorithm running in time $2^{O((n \log n)^{2/3})}$; \groenland~\cite{GroenlandKoertsSpirkl} improve this to $2^{O\left(n^{21/33 + \epsilon}\right)}$. The optimal exponent of $n$ in the exponent thus lies between $1/2$ (assuming Weak ETH) and $21/33$.

For graphs of diameter 2, Mertzios and Spirakis~\cite{MertziosSpirakis2016} give an algorithm with time complexity $2^{O(\sqrt{ n\log n})}$. It is quite simple: a graph $G$ of minimum degree $\delta$ has a dominating set of size $O\pfrac{n \log \delta}{\delta}$, which can be constructed efficiently~\cite{AlonSpencer}. Moreover, if $G$ has diameter 2, then every neighborhood is dominating, so it has a dominating set of size $\delta$. The smaller of the two dominating sets has $O(\sqrt{n\log n})$ vertices; call it $X$. Exhaustively iterate over all $\rho : X \rightarrow \{1,2,3\}$. Each such $\rho$ rules out at least one color for each $v \in V \setminus X$. This gives an instance of list coloring with lists of size 2, which can be converted into a 2-SAT instance and solved efficiently~\cite{Edwards}.
The improved algorithms for diameter 2 (\cite{DebskiPR2021}) and 3 (\cite{GroenlandKoertsSpirkl}) use a measure-and-conquer approach with several branching rules; they too use list coloring as a base case.

\subsection{Our contribution}

\begin{theorem}
    \label{theorem-main}
There is a deterministic algorithm running in time $n^{O(\log^2 n)}$ solving $3$-colorability of graphs of diameter $2$. 
\end{theorem}

Mertzios and Spirakis~\cite{MertziosSpirakis2016} reduce 3-colorability of general graphs to 3-colorability of diameter-3 graphs by embedding the input graph $G=(V,E)$ into a larger host graph $H = (W, F)$ with $V \subseteq W$. The host graph $H$ has $O(|V|^2)$ vertices and has diameter 3. Surely, the resulting graph $G + H = (W, E \cup F)$ has diameter at most 3, and a proper 3-coloring of $G+H$ contains a proper $3$-coloring of $G$. Their graph $H$ has the property that every 3-coloring $\alpha : V \rightarrow \cube$ extends to a proper $3$-coloring $\beta : W \rightarrow \cube$ of $H$. We say that $V$ is {\em shattered}. Thus, if $G$ is 3-colorable, then so is $G+H$, and this gives a reduction. 

Can we do something similar for diameter-2 graphs? No. In \cref{lemma-small-vc-dim} we show that if $H = (W,F)$ contains a shattered set $V$ of $n$ vertices, then $H$ needs itself to have at least $2^n - 1$ vertices. A polynomial-time reduction along those lines is impossible. Surprisingly, the impossibility of this simple reduction idea leads, in this case, to a good (quasipolynomial-time) algorithm.

\paragraph{Summary of the algorithm.}
Let $G = (V,E)$ be the input graph and $n = |V|$. \cref{lemma-small-vc-dim} tells us that no set of more than $\log (n+1)$ vertices is shattered. The relatively young theory of PAC list learning~\cite{BrukhimCDMY,CharikarPabbaraju} shows that this means proper 3-colorings of diameter-2 graphs are {\em learnable} (as described below) and allow for a {\em sample compression scheme}. This again implies that we can find a short list $B_1, B_2, \dots, B_m$ of ``2-boxes'' covering the set of 3-colorings of $G$. A 2-box is a Cartesian product $\prod_{v} B_v \subseteq \cube^V$ where $|B_v| \leq 2$. We then search each 2-box $B_i$ for a proper 3-coloring. This is an instance of 2-list coloring and can be solved efficiently by a reduction to 2-SAT. This is the rough sketch of the algorithm. Besides proving \cref{lemma-small-vc-dim}, the main challenge is to show that the learner can be implemented efficiently: that we can compute a kind of representation of the set of $3$-colorings of $G$ from which the learner can build an estimate of the concept space. 

\section{The algorithm}

\subsection{Shattered sets and VC dimension}

Let $C \subseteq \cube^V$. A set $X \subseteq V$ is called {\em shattered by $C$} if 
\begin{align}
\label{eqn-def-shattered}
C|_{X} = \cube^X \ . 
\end{align} 
In words, if every $\rho \in \cube^X$ can be extended to some $\alpha \in C$. The {\em VC-dimension} of $C$ is the size of a largest shattered set. Beyond the Boolean case, there are several other ways to define an analog of the VC-dimension (see Charikar and Pabbaraju~\cite{CharikarPabbaraju}); for our parameters they all agree and we therefore just call it {\em the} VC-dimension.

\begin{lemma}[Diameter-2 graphs have small VC dimension]
    \label{lemma-small-vc-dim}
Let $G=(V,E)$ be a graph of diameter $2$ and $X\subseteq V$ be a subset of its vertices. 
\begin{enumerate}
    \item If $X \subseteq V$ is shattered by the set of $3$-colorings of $G$, then $|V| \geq 2^{|X|}-1$. 
    \item If $|X| > \log(n + 1)$, then we can in polynomial time find a coloring $\rho \in \cube^X$ that cannot be extended to a proper coloring $\alpha \in \cube^V$.
\end{enumerate}
\end{lemma}

\begin{proof}

    We give an algorithm that tries to discover $2^{|X|}-1$ distinct vertices in $G$ and either succeeds or produces a precoloring $\rho \in \cube^X$ that cannot be extended to a proper coloring $\alpha \in \cube^V$.
    
    If $X$ is not independent, pick some $\{u,v\} \in E \cap \binom{X}{2}$ and take any coloring $\rho \in \cube^X$ with $\rho(u) = \rho(v)=1$. Obviously, $\rho$ cannot be extended to a proper 3-coloring of $G$ and therefore Point 2 holds. From now on we assume that $X$ is independent.

    We need a bit of terminology. Let $X', P \subseteq V$. A coloring $\rho : X' \rightarrow \cube$ {\em forces} $\tau : P \rightarrow \cube$ if for every proper 3-coloring $\alpha : V \rightarrow \cube$  with $\alpha \supseteq \rho$ also $\alpha \supseteq \tau$ holds.\footnote{Note that a precoloring $\rho$ that cannot be extended to a proper coloring would trivially force every $\tau$.} In words: if one wants to extend $\rho$ to all of $V$, then one must color $P$ as prescribed by $\tau$. 
    A set $Y \subseteq V$ is \emph{pairwise forceable from $X'$} if for every $P \subseteq Y$ with $|P| \leq 2$ and every injective coloring $\tau: P \rightarrow \cube$, there is $\rho : X' \rightarrow \cube$ that forces $\tau$. A \emph{forcing table for $Y$ from $X'$} is a lookup-table that stores, for each such $\tau$, one such $\rho$. Such a table has $3|Y| + 6 \binom{|Y|}{2}$ entries. 
    
    Write $X = \{x_1,\dots, x_k\}$ and $X_i := \{x_1,\dots,x_i\}$. For $Z \subseteq V$ we denote by $N[Z]$ the closed neighborhood of $Z$, i.e., $N[Z] := Z \cup \{ v \in V \ | \ \exists u \in Z: \{u,v\} \in E\}$. The lemma follows from the following stronger statement:
    \begin{proposition}
    There is an efficient algorithm that, given $1 \leq i \leq k-1$, a set $Y_i \subseteq N[X_i]$ that is pairwise forceable from $X_i$, and a forcing table for $Y_i$ from $X_i$, either 
    \begin{enumerate}
        \item  constructs a set $Y_{i+1} \subseteq N[X_{i+1}]$ of size $2|Y_i|+1$ that is pairwise forceable from $X_{i+1}$, together with a forcing table for $Y_{i+1}$ over $X_{i+1}$, or
        \item constructs a precoloring $\rho \in \cube^X$ that cannot be extended to a proper coloring $\alpha \in \cube^V$ of $G$. 
    \end{enumerate}
    \end{proposition} 

    We set $Y_1 := \{x_1\}$. Trivially, this is pairwise forceable from $X_1$ (itself) and the forcing table simply stores $\rho : [x_1 \mapsto b]$ for each $\tau : [x_1 \mapsto b]$. We repeatedly apply the algorithm of the proposition, constructing a set $Y_{i+1}$ from $Y_i$ as long as Point 1 of the proposition occurs. This builds a sequence $Y_1, \dots, Y_l$ with $|Y_i| = 2^i-1$. This construction can end in two ways:
    \begin{enumerate}
        \item[(i)] $l = k$, which means that $|V| \geq |Y_l| = 2^{k}-1$, proving Point 1 of the lemma.
        \item[(ii)] $l < k$ and $Y_{l+1}$ was not constructed because Point 2 of the proposition occurred, and we obtain a precoloring $\rho \in \cube^X$ that cannot be extended to a proper coloring $\alpha \in \cube^V$. This means in particular that $X$ is not shattered.
    \end{enumerate}
    So if $X$ is shattered, Case (ii) cannot happen, so (i) happens, proving Point 1 of the lemma. If $k = |X| > \log(n+1)$ then $2^k-1 > n$, so no set of vertices can have $2^k-1$ elements, which means that (i) cannot happen; so (ii) happens, giving us the precoloring $\rho \in \cube^X$, showing Point 2 of the lemma.
    \end{proof}
    Note that if $k = |X| \leq \log(n+1)$ and $X$ is not shattered, it might still happen that this algorithm constructs the full sequence $Y_1, \dots, Y_k$. This does not contradict the validity of the lemma.
\begin{proof}[Proof of the proposition]
     
    We are given a set $Y_i \subseteq N[X_i]$ together with its forcing table over $X_i$. By assumption $X$ is independent and thus $x_{i+1} \not \in Y_i$. First assume that $x_{i+1}$ is adjacent to some $y \in Y_i$. The coloring $\tau = [y \mapsto 1]$ is forced by some $\rho: X_i \rightarrow \cube$, and we can look $\rho$ up in our forcing table. The precoloring $\rho \cup [x_{i+1} \mapsto 1]$ cannot be extended to a proper 3-coloring of $G$, so Point 2 of the proposition holds.
    
    From now on, we assume that $x_{i+1} \not \in N[Y_i]$. For each $y \in Y_i$ there is a common neighbor $z = z(y)$ with $x_{i+1}$. Let $Z_i = \{ z(y) \ | \ y \in Y_i\}$. If some $z \in Z_i$ is adjacent to two $y, y' \in Y_i$, then consider $\tau = [y \mapsto 1, y' \mapsto 2]$. By the induction hypothesis there is some $\rho: X_i \rightarrow \cube$ that forces $\tau$, and we can find it in our forcing table. Then $\rho \cup [x_{i+1} \mapsto 3]$ cannot be extended to a proper $3$-coloring of $G$, and Point 2 of the proposition holds. 

    From now on, we can assume that $x_{i+1} \not \in N[Y_i]$ and all the $z(y)$ are distinct. So $|Z_i| = |Y_i|$. We set $Y_{i+1} := Y_i \cup Z_i \cup \{x_{i+1}\}$. Those three sets are disjoint and therefore $|Y_{i+1}| = 2 |Y_i| +1$. This proves the sizes part of the proposition. It remains to show that $Y_{i+1}$ is pairwise forceable from $X_{i+1}$ and that we can build its forcing table efficiently. We have to show that every $\tau := [u \mapsto a, v \mapsto b]$ on $Y_{i+1}$ is forced by some $\rho': X_{i+1} \rightarrow \cube$. Without loss of generality assume $a=1$ and $b=2$. We distinguish several cases, depending on from which of the sets $Y_i, Z_i, \{x_{i+1}\}$ constituting $Y_{i+1}$ the two vertices $u, v$ come.    
    \begin{enumerate}
    \item $u,v \in Y_{i}$. Then the forcing table for $Y_i$ contains some $\rho: X_i \rightarrow \cube$ that forces  $\tau$. Set $\rho' := \rho \cup [x_{i+1} \mapsto 1]$.
    \item $u \in Y_i, v = x_{i+1}$. Then some $\rho: X_i \rightarrow \cube$ forces $[u \mapsto 1]$ from $X_i$ and thus $\rho' := \rho \cup [x_{i+1} \mapsto 2]$ forces $\tau$ from $X_{i+1}$. 
    \item $u \in Y_i, v \in Z_i$. Here, we have to distinguish two sub-cases.
    \begin{enumerate}
    \item $u$ and $v$ are adjacent. Pick $\rho : X_i \rightarrow \cube$ that forces $[u \mapsto 1]$; then $\rho' := \rho \cup [x_{i+1} \mapsto 3]$ forces $[v \mapsto 2]$ because $v$ is a neighbor of $u$ (by assumption of this case) and of $x_{i+1}$ (by construction).
    \item $u$ and $v$ are not adjacent. We included $v$ in $Z_i$ because it is a common neighbor of $x_{i+1}$ and some $y \in Y_i$. By assumption $y \ne u$. Pick $\rho : X_i \rightarrow \cube$ forcing $[u \mapsto 1, y \mapsto 3]$. Every extension of $\rho' := \rho \cup [x_{i+1} \mapsto 1]$ to a proper $3$-coloring of $G$ must assign color $2$ to $v$, since $v$ is adjacent to both $y$ (which has color 3) and $x_{i+1}$ (which has color 1).
    \end{enumerate}
    \item $u \in Z_i$ and $v = x_{i+1}$. We chose $u$ to be in $Z_i$ because it is a common neighbor of $x_{i+1}$ and some $y \in Y_i$. Choose $\rho: X_i \rightarrow \cube$ to force $[y \mapsto 3]$. Then $\rho' := \rho \cup [x_{i+1} \mapsto 2]$ forces $[u \mapsto 1, v \mapsto 2]$. 
    \item $u, v \in Z_i$. We included them in $Z_i$ because they are common neighbors of $x_{i+1}$ and some $u', v' \in Y_i$, respectively. Pick $\rho$ to force $[u' \mapsto 2, v' \mapsto 1]$.  Then $\rho' := \rho \cup [x_{i+1} \mapsto 3]$ forces $[u \mapsto 1, v \mapsto 2]$.
    \end{enumerate}    
    We are left with the case that $\tau = [u \mapsto a]$ is a coloring of a single vertex. Since $|Y_{i+1}| = 2|Y_i|+1 \geq 3$, we can simply pick some $v \in Y_{i+1} \setminus \{u\}$ and some color $b \in \cube\setminus\{a\}$ and force $[u \mapsto a, v \mapsto b]$.
    In each case we constructed some $\rho': X_{i+1} \rightarrow \cube$ that forces $\tau$. We add the pair $(\tau, \rho')$ to the new forcing table. This concludes the proof of the proposition. 
  \end{proof}

\subsection{CSP formulas}

A \emph{$d$-valued constraint satisfaction problem} (short $d$-CSP) is like SAT, only that variables can take on values in $\{1,\dots, d\}$. Let $V$ be a set of variables. An \emph{assignment} is a function $\alpha: V \rightarrow [d]$. A \emph{clause over $V$} is an expression $c$ of the form
\begin{align*}
    (x_1 \ne b_1 \vee x_2 \ne b_2 \vee \dots \vee x_k \ne b_k) 
\end{align*}
where $x_i \in V$ and $b_i \in [d]$. We write $\var(c) = \{x_1,\dots,x_k\}$ to denote the set of variables appearing in the clause $c$.
An assignment $\alpha$ \emph{satisfies} the clause if $\alpha(x_i) \ne b_i$ for at least one $1 \leq i \leq k$. A $d$-CSP formula is an expression $F = c_1 \wedge \dots \wedge c_m$ where each $c_j$ is a clause. We call it a $(d,k)$-CSP formula if every clause contains at most $k$ variables. An assignment $\alpha$ \emph{satisfies $F$} if it satisfies all its clauses. By $\sat(F) \subseteq [d]^V$ we denote the set of all satisfying assignments.

\begin{definition}
A $(d,k)$-CSP formula over variable set $V$ is called {\em complete over $V$} if for every $X \in \binom{V}{k}$ there is a clause $c$ with $\var(c) \subseteq X$.
\end{definition}

\begin{corollary}
    Given a graph $G = (V,E)$ of diameter 2, we can, in time $n^{O(\log n)}$, construct a complete $(3,k+1)$-CSP formula $F$ over variable set $V$ with $\threecolorings(G) \subseteq \sat(F)$, where $k = \floor{\log (n+1)}$.
\end{corollary}
\begin{proof}
  Iterate over all sets $X \subseteq V$ of size $k+1$. \cref{lemma-small-vc-dim} gives us some $\rho_X \in \cube^X$ that cannot be extended to a proper 3-coloring. Thus, every proper 3-coloring $\alpha$ satisfies the constraint $c_X := \bigvee_{v \in X} (v \ne \rho_X(v))$. Then $\bigwedge_X c_X$ is our  $(3, k+1)$-CSP formula.
\end{proof}

\subsection{2-Boxes, Covers, and 2-SAT}

\begin{definition}
Let $V$ be a set of variables taking on values in $\cube$. A 2-box is a Cartesian product 
\begin{align*}
  B = \prod_{v \in V} B_v 
\end{align*}
with $B_v \subseteq \cube$ and $|B_v| \leq 2$.
\end{definition}

\begin{theorem}
    \label{theorem-find-box-cover}
Given a complete $(3,k+1)$-CSP formula $F$ over the variables $V$ we can, in time $n^{O\left(k \log n\right)}$, find a sequence 
\begin{align*}
B_1, B_2, \dots, B_m 
\end{align*}
of $m = n^{O\left(k\log n\right)}$ many $2$-boxes such that $\sat(F) \subseteq B_1 \cup B_2 \cup \dots \cup B_m$.
\end{theorem}

\begin{proof}[Proof of \cref{theorem-main}]
We apply \cref{theorem-find-box-cover} to find $B_1, \dots, B_m$. For each $1 \leq i \leq m$, we want to decide whether $B_i \cap \threecolorings(G) \ne \emptyset$. This is an instance of 2-list coloring, and we can efficiently decide it by reducing it to $2$-SAT~\cite{Edwards}. If $G$ has a proper $3$-coloring $\alpha$, then $\alpha \in \sat(F) \subseteq B_1 \cup \dots \cup B_m$ and therefore at least one call to the 2-SAT algorithm will return a satisfying assignment. Conversely, if $G$ is not 3-colorable, then none will. 
\end{proof}

The rest of this section contains a proof of \cref{theorem-find-box-cover}.

\subsection{PAC List Learning}
\label{sec:pac-list-learning}

In a nutshell, the theory of PAC list learning~\cite{CharikarPabbaraju, BrukhimCDMY} shows that, since the VC-dimension of $\sat(F)$ is small, there is a {\em sample compression and reconstruction scheme} which allows us to compress every $\alpha \in \sat(F)$ to an object of small size---concretely, a sequence of variables $(x_1,\dots,x_M) \in V^M$ and a sequence of labels $(b_1,\dots,b_M) \in \cube^M$ from which a 2-box $B$ containing $\alpha$ can be reconstructed. Their length is $M = O(k \log n)$.
\cref{theorem-find-box-cover} then follows by calling the reconstruction algorithm on every possible sequence of length $M$. The challenge is to make the reconstruction algorithm efficient. For this we have to unpack quite a bit of PAC list learning theory. 

A learning problem is defined by a {\em concept space} $\conceptspace \subseteq \cube^V$; in our case, $\conceptspace$ is $\sat(F)$, where $F$ is our complete $(3,k+1)$-CSP formula. An adversary chooses some $\alpha \in \conceptspace$. The learner is given a list of samples $\mathbf{x} = [x_1,\dots,x_s] \in V^s$, their labels $\alpha(\mathbf{x}) := [\alpha(x_1),\dots,\alpha(x_s)]$, and a {\em query} $y \in V$. Her task is to {\em list-predict} the value $\alpha(y)$, which means outputting a hypothesis $B_y \subseteq \{1,2,3\}$ with $|B_y| \leq 2$. The prediction is successful if $\alpha(y) \in B_y$. Randomly guessing a set of two colors would give the learner a success probability of $2/3$. \cite{CharikarPabbaraju} show 
that there is a deterministic learner whose success probability is at least $3/4$ if $x_1,\dots,x_s,y$ are all sampled independently from the same distribution $\mathcal{D}$ and the number $s$ of samples is at least some constant times VC-dimension of $\conceptspace$. We state the theorem formally, including the part about algorithmic efficiency that is crucial for us.

\begin{theorem}[PAC List Learning~\cite{CharikarPabbaraju}]
    \label{theorem-pac}
There is a deterministic learning algorithm \oneinclusion{} which, given a complete $(3,k+1)$-CSP formula $F$ over variable set $V$, a list of vertices $\mathbf{x} = [x_1,\dots,x_s] \in V^{s}$, a list of labels $\mathbf{b} = [b_1,\dots,b_s] \in \cube^s$, and one query point $y \in V$, outputs a set $B_y \subseteq \cube$ of at most two elements. We say the algorithm {\em succeeds} if $\alpha(y) \in B_y$ and {\em fails} otherwise. 
For every distribution $\mathcal{D}$ on $V$ and every $\alpha \in \sat(F)$, it holds that 
\begin{align}
\Pr_{\mathbf{x}, y \sim \mathcal{D}^{s+1}} 
\big[\oneinclusion(F,\mathbf{x}, \alpha(\mathbf{x}), y) \textnormal{ fails}\big] \leq \frac{3k}{s+1} \ . 
\label{eqn-pac}
\end{align}
The running time of \oneinclusion{} is $\poly(n) 2^{O(s)}$. Setting $s = 12 k$ makes the failure probability at most $1/4$.
\end{theorem}

\begin{proof}
    We follow the general outline of~\cite{CharikarPabbaraju}, simplified and tailored to our parameters (three colors; lists of size two) and augmented by showing how the learner can efficiently access the necessary information about the concept space $\sat(F)$. 

    We look at the random experiment in (\ref{eqn-pac}) from a different angle. Instead of first sampling $\mathbf{x} \sim \mathcal{D}^s$ and then $y \sim \mathcal{D}$, we write $m = s+1$, sample $[x_1, \dots, x_m] \sim \mathcal{D}^m$ and sample $J \in [m]$ uniformly at random. Then we set $y \coloneq x_J$ and $\mathbf{x} \coloneq [x_1, \dots, x_{J-1}, x_{J+1}, \dots, x_m]$. We will now argue that the success probability of the learner is at least $3/4$ for every such sequence $[x_1,\dots,x_m]$ and every $\alpha$. The only remaining randomness in this statement is the uniformly random choice of $J \in [m]$. We 
    define 
    \begin{align*}
    U := \{x_i \ | \ 1 \leq i \leq m, x_i \textnormal{ appears exactly once in the sequence.} \} \ , 
    \end{align*}
    the set of unique elements. If the query $y$ is not in $U$, then $y = x_i$ for some $i \ne J$ and the learner already knows $\alpha(x_i)$ and can answer correctly with probability 1. Otherwise, $y$ is uniformly distributed over the set $U$. The theorem follows from the following claim:
    \begin{proposition}
        \label{prop-succ-prob-when-unique}
        Let $\alpha \in \sat(F)$ and $U \subseteq V$ be fixed. There is a learning algorithm \oneinclusionnoduplicates{} which, given $y \inuar U$ and $\alpha|_{U \setminus \{y\}}$, outputs a list $B_y \subseteq \{1,2,3\}$ of size at most 2 such that 
        $\Pr_{y \inuar U} [ \alpha(y) \not \in B_y] \leq \frac{3k}{|U|}$. 
    \end{proposition}
    To see why the theorem follows, we write 
    \begin{align*}
        \Pr[\textnormal{\texttt{one-inclusion} fails}]  = & \Pr[y \not \in U] \cdot 0 +  \\
        & \Pr[y \in U] \cdot \Pr[\textnormal{\oneinclusionnoduplicates{} fails}] \\
         \leq & \frac{|U|}{m} \cdot \frac{3k}{|U|} = \frac{3k}{m} \ . 
    \end{align*}
    \begin{algorithm}[H]
    \caption{PAC 2-List Learning}
    \begin{algorithmic}[1]
    \Procedure{\oneinclusion{}}{$F, \mathbf{x} = [x_1,\dots,x_s], \mathbf{b} = [b_1,\dots,b_s], y$} 
    \If{$y = x_i$ for some $i$}
    \State \Return $\{b_i\}$
    \EndIf
    \State Set $X := [x_1,\dots,x_s,y]$ and set $U := \{x \in X \ | \ x \textnormal{ appears exactly once in } X\}$.
    \State Set $\beta := [ x_i \mapsto b_i \ | \ x_i \in U]$.
    \State \Return{$\oneinclusionnoduplicates(F, U, y, \beta)$}
    \EndProcedure
    \end{algorithmic}
    \end{algorithm}
    Here is the pseudocode for algorithm \oneinclusion. Of course, the heavy lifting is done by the call to \oneinclusionnoduplicates, which we now describe. The learner would like to compute $\sat(F)|_{U}$; however, this is NP-hard in general for a complete $(3,k+1)$-CSP formula.\footnote{Work over $\{0,1,2\}$ instead of $\{1,2,3\}$. Take a 3-CNF formula $F$, add $(x \ne 2)$ for every variable. This produces a complete $(3,3)$-CSP formula $F'$, and satisfiable if and only if $F$ is. The VC-dimension is $0$, though, since the value $2$ never appears in $\sat(F')$.}
     Even deciding whether it is empty is NP-hard. Instead, she looks at $F[U]$, the sub-formula of $F$ consisting of clauses containing only variables from $U$, and computes $\sat(F[U])$ in time $3^{|U|} \poly(n) = 2^{O(s)} \poly(n)$. It holds that $\sat(F)|_{U} \subseteq \sat(F[U]) \subseteq \cube^U$.  Furthermore, the formula $F[U]$ already witnesses that $\sat(F[U])$ has VC-dimension at most $k$: for every set $Y\subseteq U$ of $k+1$ variables, there is a clause $c$ over them; violating $c$ violates $F[U]$, so there is some assignment of $Y$ that cannot be extended to a satisfying assignment of $F[U]$. Therefore, $Y$ is not shattered by $\sat(F[U])$. The learner computes 
    \begin{align*}
    H := \sat(F[U]) \subseteq \cube^U \ . 
    \end{align*}
    For some $\rho \in \cube^U$ and $y \in U$, the {\em fiber in direction $y$ at $\rho$} is the set
    \begin{align*}
    \fiber(\rho,y) := \{ \sigma \in \cube^U \ | \  \rho(x) = \sigma(x) \quad \forall x \in U \setminus \{y\}\} \ . 
    \end{align*}
    The fiber has size three and contains $\rho$ itself. 
     For example, $\{(1211), (1221), (1231)\}$ is the fiber in direction 3 at $(1231)$. The learner constructs a 3-uniform hypergraph $(H,E)$ with 
     \begin{align*}
     E := \{\textnormal{fiber } f \textnormal{ of } \cube^U \ | \ f \subseteq H\} \ . 
     \end{align*}
    The {\em degree} of some $\rho \in H$ is the number of hyperedges $f$ containing $\rho$. We denote it by $\deg_H(\rho)$.
    For the concept $\alpha \in \sat(F)$, chosen by the adversary and unknown to the learner, let $\rho := \alpha|_{U} \in H$. The learner does not know $\rho(y)$ but knows the labels $\alpha(x)$ for each $x \in U \setminus \{y\}$. Thus, she can identify $\rho|_{U \setminus \{y\}}$ and the fiber $f := \fiber(\rho, y)$.
    She wants to list-predict the correct value, i.e., $\alpha(y)$, which equals $\rho(y)$. If $|f \cap H| = 2$ write $f \cap H = \{\rho, \sigma\}$ (note that $\rho$ is definitely in the intersection). She answers $B_y = \{\rho(y), \sigma(y)\}$, which surely contains the correct value. Same if $|f \cap H| = 1$. If $|f \cap H| = 3$, then $f \subseteq H$, so $f$ is a hyperedge of $H$, and she has to make a choice and choose two elements from $f$. Thus, her (deterministic) strategy chooses two vertices from each hyperedge $f \in E$. This is called a {\em hypergraph orientation}: 

    \begin{definition}
    An orientation of a 3-uniform hypergraph $(H,E)$ is a function 
        \begin{align*}
        \head : E \rightarrow \binom{H}{2}
        \end{align*}
        such that $\head(f) \subset f$ for all $f \in E$. The unique element of $f$ not in the head is denoted by $\tail(f) \in H$.
        The {\em out-degree} $\outdeg(\rho,\head)$ is the number of hyperedges $f$ with $\tail(f) = \rho$.  
    \end{definition}

    The next lemma, which we prove in Section~\ref{section-bound-the-max-degree}, shows that we can compute an orientation under which every $\rho$ has small out-degree.

    \begin{lemma}
        \label{lemma-small-max-out-degree}
    If $H \subseteq \cube^U$ has VC-dimension at most $k$, then there is a hypergraph orientation $\head$ such that $\outdeg(\rho, \head) \leq \ourmaxdegree{k}$ for every $\rho \in H$. This can be computed in time $\poly(|H|) = 2^{O(|U|)} = 2^{O(s)}$.
    \end{lemma}
    This is basically Corollary 6.5 of~\cite{CharikarPabbaraju}, only with a better bound because our case is simpler. The learner uses \cref{lemma-small-max-out-degree} to compute such an orientation of $(H,E)$. It is crucial that she does so {\em deterministically}, in particular that her choice of the orientation depends only on $(H,E)$, not on which variable of $U$ is the query $y$. This is because we want to argue that $y$ is still uniformly random over $U$, even when given the particular orientation.
    For which queries $y$ does the learner's prediction fail to include the correct value $\rho(y)$? Exactly those $y$ for which the fiber $f$ at $\rho$ in direction $y$ is (1) a hyperedge $\{\rho,\sigma,\tau\}$ of $(H,E)$ and (2) $\tail(f) = \rho$ because she then looks at $\head(f) = \{\sigma, \tau\}$ and makes her prediction be $\{\sigma(y), \tau(y)\}$, which does not contain $\rho(y)$. Thus out of $|U|$ possible values for $y$, her prediction will fail for exactly $\outdeg(\rho,\head)$ of them: it fails with probability $\outdeg (\rho,\head) / |U|$. This proves \cref{prop-succ-prob-when-unique} and, as argued above, \cref{theorem-pac}. 
    \end{proof}

\begin{algorithm}[H]
\caption{PAC 2-List Learning Without Duplicates}
\begin{algorithmic}[1]
\Procedure{\oneinclusionnoduplicates{}}{$F, U \subseteq V, y \in V, \beta: U \setminus \{y\} \rightarrow \cube$} 
\State Compute $H :=\sat(F[U]) \subseteq \cube^U$ and the hypergraph $(H,E)$. 
\State Orient $(H,E)$ such that its maximum out-degree is at most $\ourmaxdegree{k}$.
\State Let $e := \{\sigma \in H \ | \ \sigma(x) = \beta(x) \ \forall x \in U \setminus \{y\} \}$. 
\If{$|e| = 3$} \label{line-define-By-if}
    \State $e := \head(e)$
\EndIf
\State\Return{$B_y := \{\sigma(y) \ | \ \sigma \in e\}$.}
\EndProcedure
\end{algorithmic}
\end{algorithm}

\subsection{Boosting and Certificates}

We use the classical non-constructive boosting technique~\cite{FreundSchapire, LiptonYoung, Althoefer}, which employs von Neumann's minimax theorem~\cite{vonNeumann1928}. We view PAC 2-list learning as a game. The set $\sat(F)$ and $\alpha \in \sat(F)$ define the board. The two players Alice\footnote{Alice is {\em not} the adversary mentioned above; the adversary chooses the unknown concept $\alpha$, which in this section is considered fixed, so the adversary is not a player in this game.} and Bob play simultaneously:
\begin{itemize}
\item Alice chooses some $y \in V$.
\item Bob chooses a list $\mathbf{x} = [x_1,\dots,x_s] \in V^s$. 
\item Bob's payoff is 1 if $\alpha(y) \in \oneinclusion(F,\mathbf{x}, \alpha(\mathbf{x}), y)$ and 0 otherwise. 
\end{itemize}

\cref{theorem-pac} states that, whatever mixed strategy (i.e., distribution $\mathcal{D}$ on $V$) Alice uses, Bob has a response achieving expected payoff at least $3/4$. In the proof, Bob's (mixed) strategy is to choose $\mathbf{x} \sim \mathcal{D}^s$. By von Neumann's minimax theorem, there is some mixed strategy for Bob, i.e., a distribution $\mathcal{S}$ over lists $\mathbf{x} \in V^{s}$ such that Bob, using $\mathcal{S}$, wins with probability at least $3/4$ whatever $y \in V$ Alice chooses.\footnote{Our algorithm does not need to know $\mathcal{S}$ explicitly. It is sufficient for our analysis that this distribution {\em exists}. Indeed, $\mathcal{S}$ depends on the specific $\alpha \in \sat(F)$, and of course we cannot assume that the algorithm knows $\alpha$. As a side remark, {\em if} such $\alpha$ is known, we {\em can} compute $\mathcal{S}$ in quasipolynomial time by constructing and solving the linear program associated with the game.} Formally:
\begin{align*}
\forall y \in V: \Pr_{\mathbf{x} \sim \mathcal{S}}\big[ \alpha(y) \in \oneinclusion(F, \mathbf{x}, \alpha(\mathbf{x}), y)\big] \geq \frac{3}{4} \ . 
\end{align*}
We can now build an algorithm that takes $T$ batches of $s$ labeled samples each: $\xx := [\mathbf{x}^{(1)}, \dots, \mathbf{x}^{(T)}]$ with $\mathbf{x}^{(i)} \in V^s$ and $\bb := [\mathbf{b}^{(1)}, \dots, \mathbf{b}^{(T)}]$ with $\mathbf{b}^{(i)} \in \cube^s$, consults $\oneinclusion(F,\mathbf{x}^{(i)}, \mathbf{b}^{(i)}, y)$ for each $1 \leq i \leq T$ and finally takes a plurality vote to list-predict the value of $y$:

\begin{algorithm}[H]
\caption{Plurality Voting over PAC 2-List Learners}
\begin{algorithmic}[1]
\Procedure{\plurality{}}{$F, \xx, \bb, y$}
\For{$i=1,\dots,T$}
  \State set $B_i := \oneinclusion(F,\mathbf{x}^{(i)}, \mathbf{b}^{(i)}, y)$
  \State pick $a_i := \min \left(\cube \setminus B_i\right)$
\EndFor
\State $a := $ the value most frequent among $a_1, \dots, a_T$
\State \Return{$\cube \setminus \{a\}$}
\EndProcedure
\end{algorithmic}
\end{algorithm}

Let $\alpha \in \sat(F)$ and $y \in V$. When we sample $\mathbf{x}^{(i)} \sim \mathcal{S}$ for $i = 1,\dots, T$ (in short: sample $\xx \sim \mathcal{S}^T$) and set $\mathbf{b}^{(i)} := \alpha(\mathbf{x}^{(i)})$ (short: $\bb := \alpha(\xx)$), and then call the algorithm $\plurality(F, \xx, \bb, y)$, then for each $i$ we have $\Pr[a_i = \alpha(y)] \leq 1/4$, since this is the failure probability of $\oneinclusion{}$. If $\alpha(y)$ is the most frequent among the $a_1,\dots,a_T$, it must occur at least $T/3$ times. On average, it appears at most $T/4$ times. Since the $T$ batches of  $\xx$ are chosen independently from $\mathcal{S}$, a Chernoff bound implies that 
\begin{align}
\label{eqn-boosted-prob}
\Pr\big[ \alpha(y) \not \in \plurality(F, \xx, \bb, y)  \big] \leq \exp(-\Omega(T)) \ . 
\end{align}

\subsection{Catching \texorpdfstring{\boldmath $\alpha$}{α} in a 2-box using few samples} 

It is a standard technique to use the boosted learner \texttt{plurality} and equation (\ref{eqn-boosted-prob}) to construct a \emph{sample compression scheme}~\cite{MoranYehudayoff}: For some $T \in O(\log n)$, the error probability in (\ref{eqn-boosted-prob}) is less than $1/n$, so by a union bound, with positive probability $\plurality$ answers correctly for {\em every} $y \in V$. 

Thus, there exists a {\em short certificate for $\alpha$}: sequences $\xx \in V^{T \cdot s}$ and $\bb \in \cube^{T \cdot s}$ such that if we set $B_y := \plurality(F, \xx, \bb, y)$ for each $y \in V$, then the 2-box $B := \prod_{y \in V} B_y$ contains $\alpha$. We now iterate over all $n^{Ts}$ sequences $\xx$ of sample points and all $3^{Ts}$ sequences $\bb$ of labels and construct the corresponding 2-box using \texttt{plurality}. Since $ s = 12k$ we get $n^{O(kT)}$ 2-boxes which together cover $\sat(F)$. This proves \cref{theorem-find-box-cover}.

\section{Proof of \texorpdfstring{\cref{lemma-small-max-out-degree}}{Lemma 2.10}}
\label{section-bound-the-max-degree}

The following upper bound on the minimum (undirected) degree of $H$ holds:
\begin{lemma}
Every $H \subseteq \cube^U$ of VC-dimension at most $k$ has an element $\rho$ with $\deg_H(\rho) \leq \ourmaxdegree{k}$.
\label{lemma-small-undirected-min-degree}
\end{lemma}
This is the analogue of Lemma 6.4 in~\cite{CharikarPabbaraju}. From the lemma, \cref{lemma-small-max-out-degree} follows by repeatedly finding an element $\rho$ of minimum degree; orienting every incident hyperedge $f$ away from it, i.e., setting $\head(f) = f \setminus \{\rho\}$; then removing $\rho$ and proceeding with a smaller set $H'$, which also has VC-dimension at most $k$. This greedy process runs in time polynomial in $|H|$. 

It remains to prove \cref{lemma-small-undirected-min-degree}. Note that it makes no algorithmic claim and thus we could simply take the analogous result from~\cite{CharikarPabbaraju} without further ado. However, we include a proof, first to make this paper self-contained, second because our specific parameters (three colors, lists of size 2) make the proof much simpler, shorter, and allow us to prove better bounds.  

\begin{proof}[Proof of \cref{lemma-small-undirected-min-degree}]
    Let $E(H)$ be the set of hyperedges of $H$. Recall that this is the set of fibers $f$ in $\cube^U$ with $f \subseteq H$. We will show that $|E(H)| \leq k \cdot |H|$, and thus the average degree of $(H,E(H))$ is at most $3k$, so the minimum degree is, as well. Key to this is an operation called {\em shift}. This pushes each element $\rho \in H$ ``down'' in direction $u$ provided there is space for it. Formally, for each fiber $f$ in direction $u$ and subset $e_f \subseteq f$, let $b := |e_f|$ and define $\shift_u(e_f) := \{\sigma \in f \ | \ 1 \leq \sigma(u) \leq b \} $. For example, if $e_f = \{ \rho \cup [u \mapsto 2], \rho \cup [u \mapsto 3]\}$, then $\shift_u(e_f) = \{ \rho \cup [u \mapsto 1], \rho \cup [u \mapsto 2]\}$. Finally, 
    \begin{align*}
    \shift(H,u) :=  \bigcup_{f}  \shift_u(f \cap H) \ , 
    \end{align*}
    where the union is over all fibers $f$ in direction $u$.

    \begin{proposition}[\cite{BrukhimCDMY}]
        Shifting cannot increase the size of a projection: for $X \subseteq U$ and $u \in U$ it holds that 
        \begin{align*}
            \left| \shift(H,u)|_{X} \right| \leq \left|H|_{X} \right|
        \end{align*}        
    \end{proposition}
    \begin{proof}
        If $u \not \in X$, then shifting does not change the projected set, and $\shift(H,u)|_{X} = H|_{X}$.  For $u \in X$, we can partition $\cube^X$ into fibers in direction $u$. For each fiber $f$ of $\cube^X$ in direction $u$, we claim that 
        $\left| \shift(H,u)|_{X} \cap f \right| \leq \left|H|_X \cap f \right|$. Indeed, suppose $\shift(H,u)|_{X} \cap f$ contains $b \in \{0,1,2,3\}$ elements: 
        $\rho \cup [u \mapsto i]$ for $i = 1, \dots, b$. The ``top one'', $\rho \cup [u \mapsto b]$, is $\sigma|_{X}$ for some $\sigma \in \shift(H,u)$. Since $\sigma(u) = b$, the fiber $f'$ of $\cube^U$ at $\sigma$ in direction $u$ contains at least $b$ elements of $H$. They all differ in $u$, so the projection to $X$ is injective on $f'$, and contained in $f$. So $\left|H|_{X} \cap f \right| \geq b$. 
    \end{proof}

    \begin{corollary}
        Shifting does not increase the VC-dimension.
    \end{corollary}
    \begin{proof}
        Consider a set $X \subseteq U$. Then 
        \begin{align*}
        X \textnormal{ shattered by } \shift(H,u) & \Longleftrightarrow \left|\shift(H,u)|_{X}\right| \geq 3^{|X|} 
        \Longrightarrow \left|H|_{X}\right| \geq 3^{|X|} 
        \Longleftrightarrow X \textnormal{ shattered by } H \ . 
        \end{align*}
        So the VC-dimension of $H$ is at least that of $\shift(H,u)$. 
    \end{proof}

    \begin{proposition}
        $|E(H)| \leq |E(\shift(H,u))|$. 
    \end{proposition}
    \begin{proof}
    Our hypergraphs are $3$-uniform, so every hyperedge is a fiber $f$ of $\cube^U$. If $f$ is in direction $u$, then $\shift_u(f) = f$, so the number of hyperedges in direction $u$ does not change. Next, we argue that for every $v \ne u$, the number of hyperedges in direction $v$ does not decrease when going from $H$ to $\shift(H,u)$. For this, we fix some function $\rho: U \setminus \{u,v\} \rightarrow \cube$ and look at the 9 elements of $\cube^U$ agreeing with $\rho$. This is sometimes called a 2-dimensional fiber. We imagine $u$ to be the row index and $v$ the column index of this 2-dimensional fiber.
    \begin{figure}
        \centering
        \includegraphics[width=0.4\textwidth]{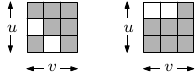}\\
        \caption{Shifting down can destroy a hyperedge but will never decrease their number.}
    \end{figure}
    If the 2-dimensional fiber contains $b$ hyperedges of $H$ in direction $v$, then there are $b$ rows that are full. So every column (read: fiber in direction $u$) contains at least $b$ elements of $H$. Shifting downwards will make sure that every column contains the elements where $u$ gets colored $1, \dots, b$. Thus, $\rho \cup [u \mapsto 1], \dots, \rho \cup [u \mapsto b]$ are $b$ fibers in direction $v$, and they are all full after the shift, i.e., they are hyperedges of $\shift(H,u)$. 
    \end{proof}

    As long as there is some $u \in U$ with $\shift(H,u) \ne H$, we replace $H$ by $\shift(H,u)$. This process decreases the sum of all values and thus ends with some $H^*$ for which $\shift(H^*,u) = H^*$ for every coordinate $u$. The set is downward-closed: if $\rho \in H^*$ and $\sigma(u) \leq \rho(u)$ for all $u \in U$, then $\sigma \in H^*$, too: otherwise $H^*$ would have a ``hole'' which would cause $\rho$ to fall down under a shift in direction $u$. Consider any $\rho \in H^*$ and let $X := \{ u \in U \ | \ \rho(u) = 3\}$. Then $X$ is shattered by $H^*$: however you change $\rho(u)$ for $u \in X$, the resulting $\sigma$ will be in $H^*$, too. Let $\norm{\rho}_3$ denote the number of coordinates at which $\rho$ is $3$. Then for every $\rho \in H^*$ we have 
    \begin{align*}
    \norm{\rho}_3 \leq \vcdim(H^*) \leq \vcdim(H) \leq k \ . 
    \end{align*}
    Here is a hypergraph orientation $\head^*$ for $H^*$: given a hyperedge $f = \{\rho, \sigma, \tau\}$ in direction $u$, let $\rho$ be the one with $\rho(u) = 3$. Then set $\tail^*(f) = \rho$ and $\head^*(f) = \{\sigma, \tau\}$. The out-degree of $\rho$ is $\outdeg(\rho, \head^*) \leq \norm{\rho}_3 \leq k$. So $H^*$ has an orientation of maximum out-degree at most $k$. 

    Is it possible to somehow ``lift'' the orientation back through the shifting process? We do not know how. But the orientation of $H^*$ proves an immediate upper bound on the number of hyperedges of $H$:
    \begin{align*}
    |E(H)| \leq |E(H^*)| = \sum_{\rho \in H^*} \outdeg(\rho,\head^*) \leq |H^*| \cdot k = |H| \cdot k \ . 
    \end{align*}
    The last equality follows since shifting does not change the number of elements. Thus the {\em average degree} of $H$ is at most $3k$, and a vertex of degree at most $\ourmaxdegree{k}$ exists. 
\end{proof}

\section{A diameter-2 graph with \texorpdfstring{\boldmath $3^{3^{k}}$}{3\^{}(3\^{}k)} vertices and a shattered set of size \texorpdfstring{$k$}{k}}

\begin{theorem}
For every $k \in \N$, there is a graph $G = (V,E)$ of diameter $2$ with a shattered set of size $k$ and at most  $3^{3^k}$ vertices.
\end{theorem}
\begin{proof}
  We build a big table in which each row corresponds to a vertex of $G$. The first $k$ rows correspond to the vertices $u_1,\dots,u_k$ of the shattered set $X$. The table has $3^k$ columns, one for each coloring $c : \{u_1,\dots,u_k\} \rightarrow \cube$. The first $k$ rows constitute the first {\em block} of the table. Below the first block, we extend the table by creating a new vertex $w$ for each set of two vertices $\{u,v\}$ from block 1 and making $w$ adjacent to $u$ and $v$. We can extend each coloring in a column to $w$ because $w$ has only two neighbors. We do this for every such pair and get $\binom{k}{2}$ new rows, each entry filled with a color in $\cube$. This is the second block. We can repeat this ad infinitum, each time adding $\binom{l}{2}$ new rows to the $l$ already existing ones.
  \begin{align*}
  \begin{array}{l|cccccccc}
    & c_1 & c_2 & c_3 & c_4 & \dots & \dots & & c_{3^k}\\ \hline
    u_1     & 1 & 1 & 1 & 1 & \dots & 3 & 3 & 3 \\
    u_2     & 1 & 1 & 1 & 1 & \dots & 3 & 3 & 3 \\
    \vdots  & \vdots  & \vdots  & \vdots  & \vdots  & \vdots& \vdots& \vdots & \vdots\\
    u_{k-1} & 1 & 1 & 1 & 2 & \dots & 3 & 3 & 3 \\
    u_{k}   & 1 & 2 & 3 & 1 & \dots & 1 & 2 & 3 \\ \hline 
    (u_1u_2) & & & & & & & & \\
    (u_1u_3) & & & & & & & & \\
    \vdots  & & & & & & & & \\
    (u_{k-1}u_k)  & & & & & & & & \\ \hline 
    (u_1(u_2u_3))  & & & & & & & & \\
    \vdots
  \end{array}
  \end{align*}
  This would create an infinite graph. However, since there are only $3^{3^k}$ different things a row can be, there will be a time when the way we extend the colorings per column gives a row that we have already seen. Let $w$ be the newly created vertex and $w'$ the old vertex. If the rows of $w$ and $w'$ show the same colors, we can merge them and still ensure that every coloring $c: X \rightarrow \cube$ can be extended! Thus, the whole process terminates with a table of width $3^k$ and height at most $3^{3^k}$. 
\end{proof}

There is a more direct way to construct this graph: take $V = \{1,2,3\}^{3^k}$ and make two vertices $u,v$ adjacent if $v_i \ne u_i$ for all $i \in \{1,\dots, 3^k\}$. This is the $3^k$-fold categorical product of the triangle. Any two vertices have a common neighbor and thus the graph has diameter 2. The shattered set $X$ can be identified by writing $V$ as 
\begin{align*}
V = \cube^{\left(\cube^{[k]}\right)} \ , 
\end{align*}
that is, a vertex $v \in V$ is a function mapping functions $f: [k] \rightarrow \cube$ to colors in $\cube$. Let $u_i$ be the function that evaluates $f$ at point $i$: 
\begin{align*}
u_i : \cube^{[k]} & \rightarrow \cube  \\
             f  & \mapsto f(i) \ . 
\end{align*}
We claim that the set $\{u_1,\dots,u_k\}$ is shattered: We have to show that every $3$-coloring $b: \{u_1,\dots,u_k\} \rightarrow \cube$ can be extended to all vertices. For this, define $\tilde{b}: [k] \rightarrow \cube$ via $\tilde{b}(i) = b(u_i)$. The coloring 
\begin{align*}
c : \cube^{\left(\cube^{[k]}\right)} & \rightarrow \cube \\
    w & \mapsto w\left(\tilde{b}\right) 
\end{align*}
satisfies $c(u_i) = u_i(\tilde{b}) = \tilde{b}(i) = b(u_i)$ and thus is an extension of $b$. It is a proper coloring: if $\{v,w\} \in E(G)$, then they differ at each coordinate, i.e., $v(f) \ne w(f)$ for all $f \in \cube^{[k]}$, so 
\begin{align*}
c(v) = v(\tilde{b}) \ne w(\tilde{b}) = c(w) \ . 
\end{align*}

\section{Open questions}

The biggest open question of this work is, of course, whether there is a {\em polynomial-time} algorithm deciding 3-colorability of diameter-2 graphs. It seems unlikely that the method of PAC learning could yield one: boosting already introduces a factor of $\log n$ in the size of the compressed sample. Yet there might be a more combinatorial way to identify a small set $X \subseteq V$ such that fixing some $\rho: X \rightarrow \cube$ rules out at least one color for every $v \in V \setminus X$. A bit like a dominating set but with ``ruling out'' using more intermediate steps. An algorithm along these lines might again look much more similar to the branching algorithms of~\cite{DebskiPR2021} and~\cite{GroenlandKoertsSpirkl}. 

Our method is not tied to graphs of diameter 2. The only point where we used this property is showing that the set of 3-colorings of such a graph has small VC-dimension (and that this can be made {\em constructive}, giving the complete $(3,k+1)$-CSP formula). Thus, our method might be applicable to other graph classes, too. 

What about graphs of diameter 3? The reduction in~\cite{MertziosSpirakis2016} of 3-colorability to 3-colorability of diameter-3 graphs constructs a graph of size $O(n^2)$ with a shattered set of $n$ vertices. Better constructions would yield better reductions and thus stronger hardness results (under Weak ETH). Better upper bounds on the size of a shattered set would, if constructive in the sense of \cref{lemma-small-vc-dim}, give better algorithms. 

Not directly tied to algorithms, but interesting in its own right: what are the best bounds for shattered sets in diameter-2 graphs? We have shown an upper bound of $\log(n+1)$ and a lower bound of $\log_3 \log_3 n$, which leaves much room for improvement. 
\section{AI Usage}

We used Anthropic's Claude to help us understand PAC list learning, boosting, and sample compression schemes. We worked with Claude to find better bounds and simpler proofs for the out-degree of the hypergraph orientation. Claude also reviewed the paper for major and minor mistakes, notational consistency, language, grammar, and spelling. 

\bibliographystyle{alpha}
\bibliography{references}

\end{document}